\documentclass[11pt]{article}
\usepackage{amsmath,amssymb,color,graphics,epsfig}

\usepackage{amsfonts,graphicx}

\makeatletter
\@addtoreset{equation}{section}
\makeatother

\usepackage{amsfonts}

\newcommand{\be}{\begin{equation}}
\newcommand{\ee}{\end{equation}}
\newcommand{\bea}{\setlength\arraycolsep{2pt} \begin{eqnarray}}
\newcommand{\eea}{\end{eqnarray}}
\newcommand{\nn}{\nonumber}

\def\ft#1#2{{\textstyle{\frac{\scriptstyle #1}{\scriptstyle #2} } }}

\def\0{{\sst{(0)}}}
\def\1{{\sst{(1)}}}
\def\2{{\sst{(2)}}}
\def\3{{\sst{(3)}}}
\def\4{{\sst{(4)}}}
\def\5{{\sst{(5)}}}
\def\6{{\sst{(6)}}}
\def\7{{\sst{(7)}}}
\def\8{{\sst{(8)}}}
\def\sst#1{{\scriptscriptstyle #1}}

\def\ep{{\epsilon}}

\begin{document}

\begin{flushright}
\end{flushright}

\vspace{15pt}
\begin{center}
{\large {\bf Accelerating, Rotating Eight-Charge Dyonic AdS Black Holes\\ in Gauged STU Supergravity}}

\vspace{10pt}
Justin F. V\'azquez-Poritz

\vspace{10pt}

{\it Physics Department, New York City College of Technology\\ The City University of New York, 300 Jay Street, Brooklyn NY 11201, USA}

\vspace{10pt}

{\it The Graduate School and University Center, The City University of New York\\ 365 Fifth Avenue, New York NY 10016, USA}

\vspace{30pt}

\underline{ABSTRACT}
\end{center}

We construct an accelerating, rotating eight-charge dyonic AdS black hole solution in four-dimensional gauged STU supergravity. The acceleration and NUT parameters can be chosen such that there are neither conical singularities nor Misner strings, leaving black holes with eight independent charges that are regular on and outside the horizon, as opposed to at most seven without acceleration. For pairwise-equal charges, we find a relatively simple solution that reduces to dyonic Kerr--NUT--AdS black holes for vanishing acceleration, charged C-metrics for vanishing rotation, and the Pleba\'nski--Demia\'nski family for vanishing scalar fields. Its supersymmetric limit includes previously conjectured black holes with spindle horizons, as well as generalizations of superstars with rotation, acceleration and NUT charge. We also find a NUT-like sector, which reduces to dyonic Taub--NUT--AdS black holes for vanishing acceleration and requires nonvanishing scalar fields.

\vfill {\footnotesize jvazquez-poritz@citytech.cuny.edu}

\thispagestyle{empty}

\pagebreak



\newpage

\section{Introduction}

Accelerating black holes are described by the C-metric \cite{Kinnersley:1970zw} and, with rotation and NUT charge, by the Pleba\'nski--Demia\'nski family \cite{Plebanski:1976gy,Griffiths:2005qp}. The force that accelerates a black hole is generally provided by a cosmic string, which manifests itself as a conical singularity along an axis. However, for AdS black holes in minimal gauged supergravity, the conical singularities can be removed by lifting the solution to eleven dimensions, in which case the horizon is a spindle \cite{Ferrero:2020twa}. In the supersymmetric limit \cite{Klemm:2013eca}, the entropy of these black holes has been derived from the dual field theory \cite{Colombo:2024mts}.

While charged accelerating black holes with rotation and nontrivial scalar fields have been found in ungauged supergravity \cite{Chong:2004na,Siahaan:2018qcw,Siahaan:2024ilq,Siahaan:2024ljt}, to our knowledge only non-rotating ones have been known in gauged supergravity \cite{Lu:2014sza,Nozawa:2022upa}. On the other hand, the near-horizon limits of supersymmetric, accelerating and rotating AdS black holes with multiple charges were constructed in \cite{Ferrero:2021ovq}, where the existence of the corresponding black holes was conjectured.

There has also been much progress on constructing rotating AdS black holes without acceleration. While the general rotating black hole with four electric and four magnetic charges in ungauged supergravity was found in \cite{Chow:2014cca}, its counterparts in gauged supergravity were initially limited to special cases, such as pairwise-equal charges \cite{Chong:2004na,Chow:2013gba,Gnecchi:2013mja,Galtsov:2025nia} and supersymmetric black holes \cite{Hristov:2019mqp}. This has recently been extended to four independent charges \cite{Ma:2026osr,Wu:2026jwa}, followed by the general eight-charge solutions without \cite{Ma:2026yij,Wang:2026xcr} and with \cite{Wu:2026yfr} NUT charge. However, the former have conical singularities unless the charges satisfy a constraint, which leaves at most seven of them independent.

This raises the possibility of using acceleration, which itself gives rise to a conical singularity, to remove the ones that are already present. In this paper, we explore this by constructing accelerating, rotating dyonic AdS black holes in gauged STU supergravity, both with pairwise-equal charges and with eight independent charges.

The rest of this paper is organized as follows. In section 2, we present the accelerating, rotating dyonic black hole solution with pairwise-equal charges. In the supersymmetric limit, it includes the black holes that were conjectured in \cite{Ferrero:2021ovq}, whose near-horizon limits are multi-charge spinning spindles. We also find a NUT-like sector of solutions which includes accelerating black holes with deformed hyperbolic horizons, free from both conical singularities and Misner strings. In section 3, we present the more general eight-charge solution and discuss its physical properties, including its horizon area, charges and angular momentum. In particular, we find that the acceleration and NUT parameters lift the constraint on the charges, so that there are black holes with eight independent charges that are regular on and outside the horizon. Lastly, section 4 provides a summary and discussion of our results.

\section{Accelerating black holes with pairwise-equal charges}

${\cal N}=2$, $U(1)\times U(1)$ gauged supergravity is the pairwise-equal truncation of the $U(1)^4$ STU truncation of ${\cal N}=8$, $SO(8)$ gauged supergravity, and an abelian truncation of ${\mathcal N}=4$, $SO(4)$ gauged supergravity \cite{Cvetic:1999au}. Its bosonic sector consists of the metric, a dilaton--axion pair $\tau=\chi+ie^{-\varphi}$ and two gauge fields with $F_i=dA_i$, $i=1,2$, and the Lagrangian is given by \cite{Chong:2004na,Cvetic:1999au}
\be
{\mathcal L} = (R-V)\ast\mathbf{1}-\ft12\ast d\varphi\wedge d\varphi-\ft12 e^{2\varphi}\ast d\chi\wedge d\chi-\ft12 e^{-\varphi}\ast F_i\wedge F_i-\ft12\chi F_i\wedge F_i\,,
\ee
where
\be
V = -g^2\big( 4+2\cosh\varphi+e^{\varphi} \chi^2\big)\,,
\ee
and the labeling index $i=1$, $2$ is summed over. The equations of motion are
\bea
R_{\mu\nu} &=& \ft12\partial_{\mu}\varphi\partial_{\nu}\varphi+\ft12 e^{2\varphi}\partial_{\mu}\chi\partial_{\nu}\chi+\ft12 e^{-\varphi}\big( F_{i\,\mu\rho}F_{i\,\nu}{}^{\rho}-\ft14 F_{i\,\rho\sigma}F_i^{\rho\sigma}g_{\mu\nu}\big)+\ft12 V g_{\mu\nu}\,,\nn\\
0 &=& \square\varphi - e^{2\varphi} (\partial\chi)^2+\ft14 e^{-\varphi} F_i^2-\partial_{\varphi} V\,,\nn\\
0 &=& \nabla_{\mu}\big( e^{2\varphi}\nabla^{\mu}\chi\big) + \ft18\ep^{\mu\nu\rho\sigma} F_{i\,\mu\nu}F_{i\,\rho\sigma}-\partial_{\chi}  V\,,\\
0 &=& \nabla_{\mu}\big( e^{-\varphi} F_i^{\mu\nu} -\ft12 \chi\,\ep^{\mu\nu\rho\sigma} F_{i\,\rho\sigma}\big)\,,\nn
\eea
with $\epsilon_{tur\phi}=+\sqrt{-g}$ in the coordinates $(t,r,u,\phi)$ used below.

\subsection{Accelerating, rotating black holes}

A solution that describes accelerating, rotating black holes is given by
\bea
ds^2 &=& \frac{1}{H^2}\left[\!-\frac{\Delta_r}{W}\,\theta_u^2+\frac{\Delta_u}{a^2W}\,\theta_r^2+W\left(\frac{dr^2}{\Delta_r}+\frac{du^2}{\Delta_u}\right)\right]\,,\qquad
\tau=i\,\frac{{\mathcal D}-{\mathcal Z} H}{{\mathcal D}+{\mathcal Z} H}\,,\nn\\
A_i &=& \frac{\sqrt2}{W}\left[{\operatorname{Re}}\big(Z_i(r+\bar{\mathcal Z})\big)\,\theta_u+\frac ua\,{\operatorname{Im}}\big(Z_i(1+\hat\alpha\bar{\mathcal Z} u)\big)\,\theta_r\right]\,,
\eea
where we use the shorthand
\be
\theta_u=\big(1-\hat\alpha^2|{\mathcal Z}|^2u^2\big)\,dt+\frac{u^2}{a}\,d\phi\,,\qquad \theta_r=a\,dt-\big(r^2-|{\mathcal Z}|^2\big)\,d\phi\,,
\ee
the various functions are given by
\bea
\Delta_u &=& k+2N u-\lambda u^2-2\hat\alpha\hat M\,u^3+\big(g^2-\hat\alpha^2\hat k\big)u^4\,,\nn\\
\Delta_r &=& \hat k-2\hat M\,r+\lambda\,r^2+2\hat\alpha N\,r^3-\hat\alpha^2k\,r^4+g^2\big(r^2-|{\mathcal Z}|^2\big)^2\,,\nn\\
H &=& 1+\hat\alpha\,ur\,,\\
\hat M &=& M+\hat\alpha|{\mathcal Z}|^2N\,,\qquad \hat k=\big(1+\hat\alpha^2|{\mathcal Z}|^4\big)k-\lambda|{\mathcal Z}|^2+\ft12\Sigma\,,\nn
\eea
and $\hat\alpha=\alpha/a$, $\alpha$ is the acceleration, $a$ the rotation parameter and $k$ and $\lambda$ are free constants. Rescalings of the coordinates remove two parameters, leaving the mass, rotation, acceleration, NUT charge and four charges.

The charge parameters have been arranged into a complex 2-vector $\mathbf{Z}=(Z_1,Z_2)=(Q_1+iP_1,\,P_2-iQ_2)$, with $\mathbf{Z}\cdot\mathbf{Z}=Z_1^2+Z_2^2$ and $\Sigma=|Z_1|^2+|Z_2|^2$, so that the complex charge ${\mathcal Z}$ is fixed in terms of the mass parameter $M$ and NUT parameter $N$ by
\be
\mathbf{Z}\cdot\mathbf{Z}=-4\,(M+iN)\,{\mathcal Z}\,.
\ee
For vanishing $N$, this reduces to the expression for the complex charge given in \cite{Vazquez-Poritz:2026osh}. Defining the complex function
\be
{\mathcal D}=r+iu+\hat\alpha|{\mathcal Z}|^2u\,,
\ee
enables us to express $W$ as
\be
W=|{\mathcal D}|^2-|{\mathcal Z}|^2H^2=\big(r^2-|{\mathcal Z}|^2\big)\big(1-\hat\alpha^2|{\mathcal Z}|^2u^2\big)+u^2\,,
\ee
so that $W>0$ is equivalent to ${\operatorname{Im}}\,\tau>0$. In addition, the scalar fields can be expressed as $e^{\varphi}=h/W$ and $\chi=f/h$ with $h=|{\mathcal D}+{\mathcal Z} H|^2$ and $f=2H\,{\operatorname{Im}}({\mathcal Z}\bar{\mathcal D})$ as in \cite{Ma:2026osr,Ma:2026yij}. With the metric, $\tau$ and $A_i$ in this form, the Maxwell equations hold for any functions $\Delta_r(r)$ and $\Delta_u(u)$, while the scalar and Einstein equations are linear in these functions and determine them up to the constants $k$ and $\lambda$.

For vanishing acceleration $\alpha=0$, this reduces to the dyonic Kerr--NUT--AdS black hole of \cite{Chow:2013gba} upon taking 
$t\to t-a\phi$. In particular, for $N=0$, the rescalings of the coordinates can be used to set $k=a^2$ and $\lambda=1+a^2g^2$. Taking $u=a\cos\theta$ gives the standard form with $\Delta_u=a^2\sin^2\theta\,(1-a^2g^2\cos^2\theta)$, $W=r^2-|{\mathcal Z}|^2+a^2\cos^2\theta$ and
\be
\Delta_r=\big(r^2-|{\mathcal Z}|^2+a^2\big)\big[1+g^2\big(r^2-|{\mathcal Z}|^2\big)\big]-2Mr+\ft12\Sigma\,.
\ee
For vanishing rotation $a\to0$ at fixed $u/a$, $k/a^2$ and $N/a$, with $\Delta_u$ vanishing at $u=\pm a$, we obtain the accelerating dyonic black holes which are the duality images of those of \cite{Lu:2014sza}. For a single charge ($Z_2=0$) without gauging, the solution is an accelerating Kerr--Sen black hole \cite{Sen:1992ua} of the C-metric type of \cite{Lu:2014sza}. This differs from the accelerating and rotating solutions of the ungauged theory in \cite{Chong:2004na,Siahaan:2018qcw,Siahaan:2024ljt}, which were generated from vacuum solutions with acceleration and for which, to our knowledge, no generalization to the gauged theory has been found. Lastly, in the limit ${\mathcal Z}\to0$ at fixed $M$ and $N$, the scalars vanish and the solution is a dyonic Kerr--Newman--NUT--AdS C-metric of the Pleba\'nski--Demia\'nski family \cite{Plebanski:1976gy,Griffiths:2005qp}.

At a root $u_\pm$ of $\Delta_u$, the Killing vector $n_\pm=w_\pm\partial_t+\partial_\phi$ with $w_\pm=-u_\pm^2/[a(1-\hat\alpha^2|{\mathcal Z}|^2u_\pm^2)]$ degenerates and its orbits close smoothly with period $\Delta\phi_\pm=4\pi a(1-\hat\alpha^2|{\mathcal Z}|^2u_\pm^2)/|\Delta_u'(u_\pm)|$. Misner strings are absent if $w_+=w_-$, i.e.\ $u_-=-u_+$, which requires
\be\label{misner}
N\big(1-\hat\alpha^2|{\mathcal Z}|^2u_+^2\big)=\hat\alpha\,M\,u_+^2\,.
\ee
For $\hat\alpha=0$ this requires $N=0$ \cite{Chow:2013gba}, and then both axes can be made smooth. For $\hat\alpha\neq0$ and $M\neq0$, (\ref{misner}) requires $N\neq0$, as for the accelerating Kerr black hole in Pleba\'nski--Demia\'nski form \cite{Griffiths:2005qp}. Thus, $N$ is not itself the NUT charge, which vanishes for $w_+=w_-$. In particular, the rescalings of the coordinates can be used to set $k=a^2$ and $u_+=a$, so that with $u=a\cos\theta$ we have
\be
N=\alpha a\hat M\,,\qquad \Delta_u=a^2\sin^2\theta\,\Big[1+2\alpha\hat M\cos\theta+\big(\alpha^2\hat k-a^2g^2\big)\cos^2\theta\Big]\,,
\ee
where $\hat M=M/(1-\alpha^2|{\mathcal Z}|^2)$ and $M$ is arbitrary. For a single electric charge, ${\mathcal Z}$ is then complex, unlike for the Kerr--Sen black hole. A second NUT parameter has also been used to remove the Misner string of accelerating, rotating black holes outside of the Pleba\'nski--Demia\'nski family \cite{Astorino:2023elf}. Choosing $\Delta\phi$ removes the conical singularity at one root but the other root then carries a conical defect, which is the cosmic string that accelerates the black hole. 

This is unavoidable for black holes with two axes, since (\ref{misner}) and $\Delta\phi_+=\Delta\phi_-$ together require $M=N=0$, for which an event horizon would require $\Sigma<0$. However, we have found numerically that there is also a parameter range with a single axis for which $W$, $\Delta_r$ and the norm of the axial Killing vector are positive outside the horizon. These solutions are rotating, accelerating, dyonic, NUT-charged black holes without conical singularities or Misner strings. They have deformed hyperbolic horizons, whose area diverges where the horizon meets the conformal boundary, as in \cite{Chen:2015zoa}.

In the absence of an acceleration horizon, the event horizon is located at the largest root $r_h$ of $\Delta_r$, where the surface gravity is $\kappa_h=|\Delta_r'(r_h)|/[2(r_h^2-|{\mathcal Z}|^2)]$ and its angular velocity is $\Omega_h=a/(r_h^2-|{\mathcal Z}|^2)$. For black holes with two axes and no Misner strings, the horizon area, electric and magnetic charges and angular momentum are
\bea
{\rm Area} &=& \frac{2\,\Delta\phi\,u_+}{a\big(1-\hat\alpha^2r_h^2u_+^2\big)}\left(r_h^2-|{\mathcal Z}|^2+\frac{u_+^2}{1-\hat\alpha^2|{\mathcal Z}|^2u_+^2}\right)\,,\nn\\
Q_{e\,i}+iQ_{m\,i} &=& \frac{\Delta\phi}{2\pi}\,\frac{u_+\,Z_i}{2\sqrt2\,a\big(1-\hat\alpha^2|{\mathcal Z}|^2u_+^2\big)}\,,\\
J &=& \left(\frac{\Delta\phi}{2\pi}\right)^2\frac{M\,u_+^3}{a^2\big(1-\hat\alpha^2|{\mathcal Z}|^2u_+^2\big)^3}\,,\nn
\eea
where $Q_{e\,i}=-\frac{1}{16\pi}\int G_i$ and $Q_{m\,i}=\frac{1}{16\pi}\int F_i$ with $G_i=e^{-\varphi}\ast F_i+\chi F_i$ and, as in \cite{Ferrero:2020twa,Ferrero:2021ovq},
\be\label{angmom}
J=\frac{\Delta\phi}{32\pi^2}\int\left[\!\ast dn+\sum_i(n\cdot A_i)\,G_i\right] ,
\ee
integrated over the horizon or any other 2-surface enclosing the black hole. Here $n=n_\pm$ is the Killing vector that vanishes on both axes. The gauge is chosen such that each $n\cdot A_i$ takes opposite values on the two axes, since $J$ depends on this choice \cite{Ferrero:2020twa,Cassani:2021dwa}. The integral for $J$ does not depend on $r$, and we evaluated it by analytic continuation to $r\to\infty$. Also, the area presented above follows directly from the metric, and the charges from the values of the gauge potentials and their duals on the two axes. For $\alpha=0$ and $\Delta\phi=2\pi/\Xi$ with $\Xi=1-a^2g^2$, these reduce to $4\pi(r_h^2-|{\mathcal Z}|^2+a^2)/\Xi$, $Z_i/(2\sqrt2\,\Xi)$ and $Ma/\Xi^2$, in agreement with \cite{Chow:2013gba} up to the normalization of the gauge fields.

In the extremal limit, $\Delta_r$ has a double root at $r=r_h$. Since $\Delta_r$ is linear in $k$ and $\lambda$, the conditions $\Delta_r(r_h)=\Delta_r'(r_h)=0$ fix them as rational functions of $r_h$ and the other parameters. With $C\equiv\ft12\Delta_r''(r_h)$, $\phi=\psi+\Omega_ht$, $r=r_h+\epsilon y$ and $t=aT/(C\Omega_h\epsilon)$, where $C>0$ since $\Delta_r>0$ outside the horizon, the limit $\epsilon\to0$ gives the near-horizon geometry
\be
ds^2=\frac{W_h}{CH_h^2}\left(\!-y^2dT^2+\frac{dy^2}{y^2}\right)+\frac{W_h}{H_h^2\Delta_u}\,du^2+\frac{\Delta_u}{\Omega_h^2W_hH_h^2}\left(d\psi+\frac{2\Omega_hr_h}{C}\,y\,dT\right)^2\,,
\ee
with $W_h=W(r_h,u)$ and $H_h=H(r_h,u)$, i.e.\ AdS$_2$ fibred over the horizon. 

After dualizing $A_1$, one can further take the supersymmetric limit using the Killing spinor equations of \cite{Ferrero:2021ovq}. For vanishing scalars, such limits were found in \cite{Klemm:2013eca}. The dilatino equation is algebraic and has a nontrivial solution only if
\bea
g^2-\hat\alpha^2k &=& \frac{g^2\eta^2+4\hat\alpha^2N^2}{\xi^2+\eta^2}\,,\qquad \xi+i\eta=\frac{Z_1-iZ_2}{{\mathcal Z}}\,,\nn\\
\lambda &=& 2\hat\alpha^2|{\mathcal Z}|^2k+\ft14\big(\xi^2+\eta^2\big)-\frac{2\big(g^2\xi\eta+4\hat\alpha^2MN\big)}{\hat\alpha\big(\xi^2+\eta^2\big)}\,.
\eea
The gravitino equation imposes no further conditions and can be solved for the Killing spinor. The solutions are generically 1/4-BPS. In this case, $(g^2-\hat\alpha^2k)\,\Delta_r=|{\mathcal P}(r)|^2$ with ${\mathcal P}$ quadratic in $r$ and ${\operatorname{Im}}\,{\mathcal P}=\ft12g\,(\eta\,r-P_1-P_2)$, so that $\Delta_r$ is a sum of squares since $g^2-\hat\alpha^2k>0$.
Hence supersymmetric horizons are extremal, and occur when the real and imaginary parts of ${\mathcal P}$ share a root, which requires
\be
r_h=\frac{P_1+P_2}{\eta}\,,\qquad \hat\alpha=\frac{\xi}{\eta\,\big(r_h^2-|{\mathcal Z}|^2\big)}\,.
\ee
The near-horizon limits are the rotating, multi-charge AdS$_2\times$spindle \cite{Ferrero:2020twa} solutions of \cite{Ferrero:2021ovq}, where the existence of such black holes was conjectured. For example, we have found numerically a black hole without Misner strings whose horizon is a spindle with conical deficits $2\pi(1-1/m_\pm)$, where $(m_+,m_-)=(1,3)$.

Alternatively, taking the supersymmetric limit away from extremality yields solutions with $\Delta_r>0$ and a nakedly singular surface at $W=0$, which are generalizations of the superstars of \cite{Leblond:2001gn} to rotation, acceleration and NUT charge. At $N=0$ and $\alpha\to0$, for which $\xi\to0$ with $\xi/\hat\alpha$ fixed, they include supersymmetric members of the family of \cite{Chong:2004na}, and in the static limit they reduce to the pairwise-equal superstar, i.e.\ the static black hole of \cite{Duff:1999gh,Cvetic:1999xp} with vanishing mass parameter.

\subsection{A NUT-like sector}

The accelerating, rotating black hole solutions in the previous section can be generalized to include an additional constant $b$ which, like $a$, contributes to the twist $\theta_u\wedge d\theta_u$. We now use $\hat u=u/a$, so that $H=1+\alpha\hat u r$ and $a$ may vanish, and with ${{\mathcal C}}=|{\mathcal Z}|^2-b^2$ we define
\bea
{\mathcal D} &=& r+i(b+a\hat u)+\alpha\hat u({\mathcal C}-ibr)\,,\quad W=|{\mathcal D}|^2-|{\mathcal Z}|^2H^2\,,\nn\\
\theta_u &=& \big(1-\alpha^2{\mathcal C}\hat u^2\big)\,dt+\big(a\hat u^2+2b\hat u\big)\,d\phi\,,\quad
\theta_r=(a-2\alpha br)\,dt-\big(r^2-{\mathcal C}\big)\,d\phi\,.
\eea
Then
\bea
ds^2 &=& \frac{1}{H^2}\left[\!-\frac{\Delta_r}{W}\,\theta_u^2+\frac{\Delta_u}{W}\,\theta_r^2+W\left(\frac{dr^2}{\Delta_r}+\frac{d\hat u^2}{\Delta_u}\right)\right]\,,\qquad
\tau=i\,\frac{{\mathcal D}-{\mathcal Z} H}{{\mathcal D}+{\mathcal Z} H}\,,\nn\\
A_i &=& \frac{\sqrt2}{W}\Big[{\operatorname{Re}}\big(Z_i(r+\bar{\mathcal Z}-ib)\big)\,\theta_u+\hat u\,{\operatorname{Im}}\big(Z_i(1+\alpha(\bar{\mathcal Z}+ib)\hat u)\big)\,\theta_r\Big]\,,
\eea
with 
\be
\Delta_u=\sum_{j=0}^4k_j\hat u^j\,,\qquad \Delta_r=-\alpha^2r^4\sum_{j=0}^4k_j\left(\!-\frac{1}{\alpha r}\right)^j+g^2\big[(r^2-{\mathcal C})^2+(2br-a/\alpha)^2\big]\,,
\ee
and
\bea
k_1 &=& \frac{2}{a}\Big[N+b\big(k_2-4g^2b^2\big)+2\alpha^2b\big({\mathcal C}+2b^2\big)k_0\Big]\,,\nn\\
k_3 &=& -\alpha^2{\mathcal C}k_1-4ab\big(\alpha^2k_0-g^2\big)-2\alpha M\,,\nn\\
k_4 &=& g^2\big(a^2+4\alpha^2b^2{\mathcal C}\big)-\alpha^2\Big[\big(a^2+\alpha^2{\mathcal C}({\mathcal C}+4b^2)\big)k_0+{\mathcal C}\,k_2+\ft12\Sigma-2bN\Big]\,.
\eea
Here $M$, $N$, $Z_i$ and $\Sigma$ are as in section 2.1, with $\mathbf{Z}\cdot\mathbf{Z}=-4(M+iN){\mathcal Z}$, and $\Delta_u$ has been rescaled by $1/a^2$. For $a=0$, the first relation is replaced by $N=-b(k_2-4g^2b^2)-2\alpha^2b({\mathcal C}+2b^2)k_0$, and $k_1$ is free. As in section 2.1, the equations of motion determine $\Delta_r$ and $\Delta_u$ up to two free constants.

Real M\"obius maps of $\hat u$ and $-1/(\alpha r)$, applied together, and constant complex rescalings of $\alpha\,dt+i\,d\phi$ map this family to itself, while preserving
\be\label{eq:rho}
\rho=\frac{4\alpha^2b^2{{\mathcal C}}-a^2}{4\alpha^2|{\mathcal Z}|^4}\,.
\ee
If $\rho<0$ they remove $b$, and if $\rho>0$ they remove $a$. We refer to these as the Kerr-like and NUT-like sectors, respectively. The two sectors meet at $\rho=0$, which includes the $a=b=0$ members. For $\alpha\neq0$ and nonzero gauge fields, no isometry, homothety or duality relates the two sectors.

The $a=0$ solution is invariant under $b\to-b$ and $b^2\to|{\mathcal Z}|^2-b^2$, and so we may take $0<b\le|{\mathcal Z}|/\sqrt2$. At $\alpha=0$, this reduces to a non-rotating dyonic Taub--NUT--AdS black hole with scalar hair, whose NUT charge is set by $b$. It is likewise unrelated to the rotating solutions, since $\tau$ depends on $r$ alone rather than on both $r$ and $\hat u$. For vanishing scalars, ${\mathcal Z}=0$ and ${\mathcal C}=-b^2$, and the $a=0$ solution is the accelerating Taub--NUT--AdS black hole of \cite{Astorino:2023uim} and its charged generalization \cite{Astorino:2024bfl}. The numerator of \eqref{eq:rho} is then $-4\alpha^2b^4-a^2<0$, so only the Kerr-like sector occurs. Thus, the above maps take this solution to the Pleba\'nski--Demia\'nski form with $b=0$ and $a\neq0$, as was shown in \cite{Ovcharenko:2024yyu,Wu:2024tuh} and, with a cosmological constant, in \cite{Ovcharenko:2025fxg}. On the other hand, for $|{\mathcal Z}|>b$ the $a=0$ solution is in the NUT-like sector and cannot be mapped to one with $b=0$.

For $\rho>0$, for which we set $a=0$, there are black holes with a single axis at $\hat u=\hat u_a$ where the Killing vector $n_a=w_a\partial_t+\partial_\phi$ with $w_a=-2b\hat u_a/(1-\alpha^2{{\mathcal C}}\hat u_a^2)$ vanishes, and its orbits close smoothly with period $\Delta\phi_a=4\pi|1-\alpha^2{{\mathcal C}}\hat u_a^2|/|\Delta_u'(\hat u_a)|$, so that there is neither a conical singularity nor a Misner string. Their horizons are deformed hyperbolic, and become hyperbolic as $\alpha\to0$.

For the supersymmetric limit of this sector, for which we take $a=0$ and $b\neq0$, the analysis of section 2.1 now gives
\be
g^2-\alpha^2k_0=\frac{16g^2b^2p^2+(\xi p+\eta q)^2}{16b^2(p^2+q^2)}\,,\qquad
\alpha k_1=\frac{(\eta p-\xi q)(\xi p+\eta q)-16g^2b^2pq}{4b(p^2+q^2)}\,,
\ee
where $p=P_1+P_2+b\,\xi$ and $q=Q_1+Q_2+b\,\eta$. Again, $\Delta_r$ is a sum of squares, and so supersymmetric solutions with horizons are extremal. The horizon is at $r_h=p/\eta$ and requires $r_h^2={\mathcal C}+2bq/\eta$. Without acceleration, the supersymmetric solutions have $\xi=0$ and form two branches. For $q=0$, they are 1/2-BPS, NUT-charged superstars, which reduce to the superstars discussed in section 2.1 as $b\to0$. For $\eta=\pm4gb$, they coincide with the supersymmetric Taub--NUT--AdS black holes of \cite{Colleoni:2012jq}, up to the electromagnetic duality of one gauge field. Their horizons are necessarily hyperbolic. In the single-axis domains described above, there are also accelerating, supersymmetric black holes with NUT charge and a deformed hyperbolic horizon of the type in \cite{Chen:2015zoa}, without conical singularities or Misner strings. For example, for $g=\alpha=1$, $b=\ft14$, ${\mathcal Z}=i$, $P_1=Q_2=\ft12$ and $Q_1=P_2=0$,
\be
\Delta_u=-\ft1{32}\,\hat u\,(\hat u+1)(5\hat u-4)^2\,,\qquad \Delta_r=\big(r-\ft54\big)^2\big[(r+1)^2+\ft1{16}\big]\,,
\ee
where the axis is at $\hat u=0$, the horizon is at $r=\ft54$ and $-\ft45<\hat u<0$.

\section{Accelerating black holes with eight independent charges}

We now turn to the more general $U(1)^4$ theory. Throughout this section, we follow the conventions and notation of \cite{Ma:2026yij}, which are largely based on those of \cite{Chong:2004na,Ma:2026osr}. The general eight-charge rotating solution without acceleration or NUT charge was found in \cite{Ma:2026yij,Wang:2026xcr}, and the one with NUT charge in \cite{Wu:2026yfr}. The equations of motion are given in the frame presently used in \cite{Ma:2026yij}.

The bosonic sector consists of the metric, four $U(1)$ gauge fields and three complex scalars $\tau_A=\chi_A+ie^{-\varphi_A}$, $A=1,2,3$. The bosonic Lagrangian can be written in the frame (for the ungauged theory) of the $T^2$ reduction of the $D=6$ bosonic string as
\bea
\mathcal{L} &=& (R-V)\ast\mathbf{1} - \ft12\sum_{A=1}^{3}\big(\!\ast d\varphi_A\wedge d\varphi_A + e^{2\varphi_A}\ast d\chi_A\wedge d\chi_A\big) + \mathcal{L}_K\,, \nn\\
V &=& -g^2\sum_{A=1}^{3}\big(2\cosh\varphi_A + \chi_A^2\,e^{\varphi_A}\big)\,,\\
\mathcal{L}_K &=& -\ft12\,e^{-\varphi_1}\Big(e^{\varphi_2-\varphi_3}\ast F_{(2),1}\wedge F_{(2),1} + e^{\varphi_2+\varphi_3}\ast F_{(2),2}\wedge F_{(2),2} + e^{-\varphi_2+\varphi_3}\ast {\mathcal F}^1_{(2)}\wedge {\mathcal F}^1_{(2)} \nn\\
&& + e^{-\varphi_2-\varphi_3}\ast {\mathcal F}^2_{(2)}\wedge {\mathcal F}^2_{(2)}\Big) - \chi_1\big(F_{(2),1}\wedge {\mathcal F}^1_{(2)} + F_{(2),2}\wedge {\mathcal F}^2_{(2)}\big)\,,\nn
\eea
with
\bea
F_{(2),1} &=& dA_{(1),1} - \chi_2\, d{\mathcal A}^2_{(1)}\,,\qquad F_{(2),2} = dA_{(1),2} + \chi_2\,d{\mathcal A}^1_{(1)} - \chi_3\,dA_{(1),1} + \chi_2\chi_3\,d{\mathcal A}^2_{(1)}\,,\nn\\
{\mathcal F}^1_{(2)} &=& d{\mathcal A}^1_{(1)} + \chi_3\,d{\mathcal A}^2_{(1)}\,,\qquad\quad {\mathcal F}^2_{(2)} = d{\mathcal A}^2_{(1)}\,.
\eea
Here $(A_{(1),1},A_{(1),2})$ are the winding modes and $({\mathcal A}^1_{(1)},{\mathcal A}^2_{(1)})$ the Kaluza--Klein modes.

\subsection{The solution}

The accelerating, rotating eight-charge dyonic AdS black hole solution has $g$ and the ten parameters $(\mu,a,\delta_1,\dots,\delta_4,\gamma_1,\dots,\gamma_4)$ of the solution in \cite{Ma:2026yij}, along with two new ones: the acceleration $\alpha$ and the NUT parameter $\ell$. We make extensive use of their shorthand in order to present the solution in as manageable a form as possible. Namely, $s_i=\sinh\delta_i$, $c_i=\cosh\delta_i$, $\hat s_i=\sinh\gamma_i$, $\hat c_i=\cosh\gamma_i$ and $c_{i_1\cdots i_n}=c_{i_1}\cdots c_{i_n}$, and likewise for $s$, $\hat s$, $\hat c$. A bar over indices denotes the complementary indices in $\{1,2,3,4\}$, so that $c_{\bar\imath}=\prod_{k\neq i}c_k$ and $\hat s^{\,2}_{\overline{ij}}=\prod_{k\notin\{i,j\}}\hat s_k^2$, and unrestricted sums run over $\{1,\dots,4\}$. Their constants are
\bea
m_1 &=& 1+\ft12\sum_i\big(s_i^2+\hat s_i^2\big)-\sum_is_i^2\hat s_i^2+\ft12\left(\sum_is_i^2\right)\left(\sum_i\hat s_i^2\right)\,,\quad
m_2 = \sum_is_ic_i\big(\hat s_i\hat c_{\bar\imath}-\hat c_i\hat s_{\bar\imath}\big)\,,\nn\\
n_1 &=& \sum_i\hat s_i\hat c_i\big(c_is_{\bar\imath}-s_ic_{\bar\imath}\big)\,,\quad
n_2 = (c_{1234}-s_{1234})(\hat c_{1234}-\hat s_{1234})+\sum_{i<j}s_{ij}c_{\overline{ij}}\big(\hat c_{ij}\hat s_{\overline{ij}}-\hat s_{ij}\hat c_{\overline{ij}}\big)\,,\nn\\
{\mathcal N} &=& \sqrt{n_1^2+n_2^2}\,,\qquad v=-\frac{2\mu}{{\mathcal N}}\big(m_1n_1+m_2n_2\big)\,,\qquad \Xi=1-a^2g^2\,,\label{constants}
\eea
and we define
\bea
\Lambda_0 &=& 4\mu^2\left(c_{1234}\hat s_{1234}+s_{1234}\hat c_{1234}+\sum_{i<j}s_{ij}c_{\overline{ij}}\,\hat s_{ij}\hat c_{\overline{ij}}\right)\,,\qquad M=\frac{\mu}{{\mathcal N}}(n_2m_1-n_1m_2)\,,\nn\\
\Lambda_1 &=& 2\mu {\mathcal N}\,,\qquad D=r^2+d_1r+d_0\,,\qquad d_0=a^2-\frac{\mu^2n_1^2}{{\mathcal N}^2}\,,\qquad
d_1=-\frac{2\mu n_2}{{\mathcal N}}\,,\\
\Lambda_2 &=& 4\mu^2\left\{1+\sum_i\big(s_i^2+\hat s_i^2+2s_i^2\hat s_i^2\big)+\sum_{i\neq j}s_i^2\hat s_j^2+\left(\sum_is_i^2\right)\left(\sum_{j<k}\hat s_{jk}^2\right)\right.\nn\\
&& +\left(\sum_i\hat s_i^2\right)\left(\sum_{j<k}s_{jk}^2\right)+\sum_{i<j}\Big[s_{ij}^2+\hat s_{ij}^2+2s_{ij}^2\big(\hat s_{ij}^2+\hat s_{\overline{ij}}^{\,2}\big)+2s_{ij}c_{ij}\big(\hat s_{ij}\hat c_{ij}+\hat s_{\overline{ij}}\hat c_{\overline{ij}}\big)\Big]\nn\\
&& \left.\vphantom{\sum_{i<j}}-n_1^2-n_2^2\right\}-\frac{2\mu n_1}{{\mathcal N}}v\,.\nn
\eea

With $\hat\alpha=\alpha/a$ as in section 2, the acceleration and NUT constants enter through the polynomials
\bea
F &=& D\,(D+4Mr+\Lambda_2)+(\Lambda_1r+\Lambda_0)^2+\hat\alpha\,(B_4-B_3r)\,,\nn\\
L &=& \Lambda_1r+\Lambda_0-\hat\alpha\,\ell r^3\,,\qquad \Delta^0_r=D-\alpha^2r^4\,,\nn\\
S &=& (a^2-u^2)(a^2-u^2-2uv)+\ell^2u^2+\hat\alpha\,(B_0+B_1u)\,,
\eea
with four constants $B_k$ fixed below. We write $F=\sum_k\Phi_kr^k$ and $S=\sum_k\Psi_ku^k$. The remaining functions follow from these and from one further quartic polynomial ${\mathcal K}(r)=\sum_k{\mathcal K}_kr^k$ by the involution $r\leftrightarrow-1/(\hat\alpha u)$. We denote the images of $F$, $L$, $\Delta^0_r$ and ${\mathcal K}$ by a subscript $u$ and that of $S$ by a subscript $r$, which indicates the variable that they depend on. Including prefactors that make them polynomials, they are
\bea
F_u(u) &=& (\hat\alpha u)^4F\!\left(\!-\frac{1}{\hat\alpha u}\right)\,,\quad S_r(r)=(\hat\alpha r)^4S\!\left(\!-\frac{1}{\hat\alpha r}\right)\,,\quad L_u(u)=\hat\alpha^2u^4\,L\!\left(\!-\frac{1}{\hat\alpha u}\right)\,,\nn\\
\Delta^0_u(u) &=& -\hat\alpha^2u^4\,\Delta^0_r\!\left(\!-\frac{1}{\hat\alpha u}\right)\,,\quad {\mathcal K}(r)=\frac{FS_r-L^2}{\Delta^0_r}\,,\quad {\mathcal K}_u(u)=-\hat\alpha^2u^4\,{\mathcal K}\!\left(\!-\frac{1}{\hat\alpha u}\right)\,,
\eea
as in the Pleba\'nski--Demia\'nski metrics, where one polynomial appears with both the radial and angular coordinates. The $B_k$ are fixed by requiring that $\Delta^0_r$ divides $FS_r-L^2$, so that ${\mathcal K}$ is a polynomial. This gives four conditions. $B_0$ is the root of a sextic that stays finite as $\alpha\to0$, and $B_1$, $B_3$, $B_4$ are rational in $B_0$. The above functions combine into
\bea
\Delta_r &=& \Xi\,\Delta^0_r+g^2F\,,\qquad \Delta_u = \Xi\,\Delta^0_u+g^2S\,,\qquad \Delta_\theta=\Xi\,F_u+g^2{\mathcal K}_u\,,\qquad H=1+\hat\alpha\,ur\,,\nn\\
W^2 &=& F_u F+2L_u L+S\,S_r-\Delta^0_u\,{\mathcal K}-\Delta^0_r\,{\mathcal K}_u\,.
\eea
At $\alpha=\ell=0$, these are the $\Delta_r$, $\Delta_\theta$, $\Delta_u=(a^2-u^2)\Delta_\theta$ and $W^2$ found in \cite{Ma:2026yij}.

With the above definitions, we can now present the solution. The metric is
\bea
ds^2 &=& \frac{1}{\Xi H^2W}\left\{\big[\Delta_u(\Xi S_r+g^2{\mathcal K})-\Delta_r\Delta_\theta\big]dt^2 - \frac{2}{a}\big(\Delta_rL_u+\Delta_uL\big)\,dt\,d\phi\right.\nn\\
&& \left.+\frac{1}{a^2}\big(\Delta^0_u F-\Delta^0_r S\big)\,d\phi^2\right\} +\frac{W}{H^2}\left(\frac{dr^2}{\Delta_r}+\frac{du^2}{\Delta_u}\right)\,,
\eea
and the scalars are $e^{\varphi_A}=h_A/W$ and $\chi_A=f_A/h_A$ with
\bea
h_A &=& T_A+H\,{\operatorname{Re}}\big(\boldsymbol{\zeta}_A\cdot\mathbf{v}\big)\,,\qquad f_A=H\,{\operatorname{Im}}\big(\boldsymbol{\zeta}_A\cdot\mathbf{v}\big)\,,\qquad \mathbf{v}=(r,\hat\alpha\,ur-1,-u)\,,\nn\\
T_A &=& \nu_AH^2+(1+\hat\alpha^2\Psi_0)\,r^2+(1+\hat\alpha^2\Phi_0)\,u^2+\ft16(\Phi_2+\Psi_2)\big(1-4\hat\alpha\,ur+\hat\alpha^2u^2r^2\big)\nn\\
&& +\ft12(1-\hat\alpha\,ur)\big[(\Phi_3-\hat\alpha\Psi_1)\,r+(\Psi_3-\hat\alpha\Phi_1)\,u\big]\,,
\eea
where, for each $A=1,2,3$, $\nu_A$ is a real constant and $\boldsymbol{\zeta}_A$ is a constant complex 3-vector. The scalar constants are fixed by the polynomial identity in $r$ and $u$:
\be
T_A^2-H^2\,\big|\boldsymbol{\zeta}_A\cdot\mathbf{v}\big|^2=W^2\,.
\ee
This gives a sextic for $\nu_A$. Four of its roots stay finite as $\alpha\to0$, and the $\nu_A$ are the three of these that sum to zero. Requiring the $\nu_A$ to be real restricts the ranges of $\alpha$ and $\ell$. The identity then determines $\boldsymbol{\zeta}_A$ up to a phase and complex conjugation. The phases are arbitrary, since they correspond to the residual $SO(2)^3$ symmetry of the gauged theory. The choice between $\boldsymbol{\zeta}_A$ and $\bar{\boldsymbol{\zeta}}_A$ is fixed by requiring that, for suitable phases, $h_A$ and $f_A$ reduce to those of \cite{Ma:2026yij} at $\alpha=\ell=0$.

The gauge fields have the same form as in \cite{Ma:2026yij}: $A_{(1),1}=M_1$, $A_{(1),2}=E_2$, ${\mathcal A}^1_{(1)}=M_3$ and ${\mathcal A}^2_{(1)}=E_4$, with
\be\label{Ei}
E_i=\frac{2\mu}{\sqrt\Xi\,W^2}\big({\mathcal V}_i\,\omega_1+{\mathcal L}_i\,\omega_2\big)+\frac{2\mu}{\sqrt\Xi}\left[\big(g^2\lambda_i-\Xi\,Y_i'\big)\,u\,dt+p_i\,\frac{u}{a}\,d\phi\right]\,,
\ee
where $Y_i'=dY_i/du$ and
\bea
\omega_1 &=& \big[\Delta^0_r\Delta_\theta-\Delta_uS_r-g^2L_u L\big]dt+\big(\Delta^0_u L+\Delta^0_r L_u\big)\frac{d\phi}{a}\,,\nn\\
\omega_2 &=& \big[L\Delta_\theta+L_u\,(\Xi S_r+g^2{\mathcal K})\big]dt+\big(S\,S_r+L_u L-\Delta^0_u{\mathcal K}\big)\frac{d\phi}{a}\,.
\eea
For nonzero $\hat\alpha$, the linear functions ${\mathcal V}_i$ and ${\mathcal L}_i$ of \cite{Ma:2026yij} generalize to
\bea
{\mathcal V}_i &=& \lambda_i\!\left(u-\ft{\mu n_1}{{\mathcal N}}\right)+\mu{\mathcal C}_i-q_i\!\left({\mathcal K}_1+\ft{{\mathcal K}_0}{r}\right)+N_i\!\left(\Lambda_1+\ft{\Lambda_0}{r}\right)+\frac{(q_i+rY_i){\mathcal K}-(N_i-rX_i)L}{rS_r}\,,\nn\\
{\mathcal L}_i &=& 2\mu{\mathcal D}_i-p_i\left(u-\ft{\mu n_1}{{\mathcal N}}\right)-N_i\!\left(d_1+\ft{d_0}{r}\right)-q_i\!\left(\Lambda_1+\ft{\Lambda_0}{r}\right) +\frac{(N_i-rX_i)\Delta^0_r+(q_i+rY_i)L}{rS_r}\,,\nn\\
X_i &=& x_i+\hat\alpha^2\big(\Lambda_0\lambda_i+{\mathcal K}_0\,p_i\big)u\,,\qquad Y_i=y_i+\hat\alpha^2\big(d_0\lambda_i-\Lambda_0\,p_i\big)u\,.
\eea
The $M_i$ follow from the $E_i$ by $(q_i,\lambda_i,{\mathcal C}_i,N_i,{\mathcal D}_i,p_i,x_i,y_i)\to(p_i,N_i,\tilde{\mathcal C}_i,-\lambda_i,-\tilde{\mathcal D}_i,-q_i,\tilde x_i,\tilde y_i)$. The 8 constants per field enter linearly and depend on the $SO(2)^3$ frame of the scalars. The Maxwell equations fix the 32 constants up to an overall scale, which the Einstein equations fix up to a sign. We found this solution from a polynomial ansatz, and have verified that all of the equations of motion are satisfied. At $\alpha=0$, $H=F_u=S_r=1$ and the $B_k$ drop out. For $\ell=0$ the solution is then the eight-charge rotating dyonic AdS black hole of \cite{Ma:2026yij}, and for $\ell\neq0$ it is a rotating eight-charge black hole with NUT charge, which is $\ell/2$ for $g=0$.

This solution also includes a NUT-like sector. Up to a redefinition of the gauge field constants, $\mu$, $\delta_i$ and $\gamma_i$ enter only through $d_0$, $d_1$, $M$, $v$ and $\Lambda_k$, which are functionally independent. Thus, these can be taken to be arbitrary real constants, and other roots can be chosen for $B_0$ and $\nu_A$ with $\sum_A\nu_A=0$, provided that the fields are real. For $\alpha=0$, this includes the NUT-charged black holes found independently in \cite{Wu:2026yfr}. The solution in section 2.1 is a special case with $\boldsymbol\zeta_2=\boldsymbol\zeta_3=0$, for which $\tau_2=\tau_3=i$. We have found numerically that there are also eight-charge NUT-like black holes with a single axis and without conical singularities or Misner strings, as in section 2.2.

\subsection{Physical properties}

We will now briefly discuss some of the physical properties of these black hole solutions. The region outside the event horizon at $r=r_h$ extends in the radial direction to the conformal boundary at $H=0$, i.e.\ $r=-1/(\hat\alpha u)$. Thus, for $\hat\alpha u>0$, it actually includes negative values of $r$ as well as $r=\infty$, which is at a finite distance from the horizon. The angular coordinate lies in the range $u_-\le u\le u_+$, where the axes $u_\pm$ are the roots of $\Delta_u$ near $\pm a$. There is no curvature singularity outside the event horizon provided that the polynomial $W^2$ is positive throughout this region. At $H=0$, one finds that $W=\hat\alpha^2(u^2F+r^2S)$ and all of the scalars vanish, so that for $g\neq0$ the solution is asymptotically locally AdS with radius $1/g$. For $g=0$, $\Delta_r$ has another root at $r\approx1/\alpha$, which is an acceleration horizon. For $g\neq0$, this is absent if the acceleration is sufficiently small.

At $u=u_\pm$, the Killing vector
\be
n_\pm=w_\pm\partial_t+\partial_\phi\,,\qquad w_\pm=-\frac{L_u(u_\pm)}{a\,\Delta_\theta(u_\pm)}\,,
\ee
degenerates and its orbits close smoothly with period
\be
\Delta\phi_\pm=\frac{4\pi a\sqrt{\Xi\,\Delta_\theta(u_\pm)}}{|\Delta_u'(u_\pm)|}\,.
\ee
In general $\Delta\phi_+\neq\Delta\phi_-$, so only one axis can be made regular and the other carries a conical defect. For $g=0$, this is the cosmic string that accelerates the black hole. For $g\neq0$, the solution can be lifted to eleven dimensions on $S^7$ using the embedding of gauged STU supergravity given in \cite{Azizi:2016noi}. As for the spindles of \cite{Ferrero:2020twa,Ferrero:2021ovq}, the conical singularities are then resolved if $\Delta\phi_\pm=m_\pm\Delta\phi$ and the four magnetic fluxes in the $SO(8)$ frame are $\frac{g}{4\pi}\int F_I=\frac{p_I}{m_+m_-}$, where $m_+$ and $m_-$ are coprime integers and the integers $p_I$ are coprime to both. We have found numerically that these conditions can be satisfied without Misner strings, for example with $(m_+,m_-)=(5,7)$ and $p_I=(-2,-1,3,6)$.

For $g=0$, the parameter $M$ is the mass of the black hole at $\alpha=0$ \cite{Ma:2026yij}. This is consistent with the tension of the cosmic string. Namely, $\Delta\phi_-/\Delta\phi_+=1+4M\alpha+O(\alpha^2)$, so that choosing $\Delta\phi=\Delta\phi_+$ gives a string along $u=u_-$ with deficit angle $8\pi M\alpha+O(\alpha^2)$. Its tension is thus $M\alpha+O(\alpha^2)$, which is the force needed to give a mass $M$ the acceleration $\alpha$. For $g\neq0$, the mass at $\alpha=\ell=0$ is instead $M/\Xi$ \cite{Ma:2026yij}, and for finite $\alpha$, $M$ should be regarded only as a mass parameter.

Misner strings are absent if and only if $w_+=w_-$, and the NUT charge is $Q_{\rm NUT}=-(w_+-w_-)\Delta\phi/(8\pi)$. For $g=0$ and $\ell$ of order $\alpha$, this is
\be
Q_{\rm NUT}=\ft12\ell-\alpha\mu a{\mathcal N}+O(\alpha^2)\,.
\ee
Thus, even for $\ell=0$, a black hole that is both rotating and accelerating has Misner strings. These can be removed by a suitable choice of $\ell$.

The angular velocity and surface gravity of the event horizon are
\be
\Omega_h=\frac{\Xi a L(r_h)}{F(r_h)}\,,\qquad \kappa_h=\frac{|\Delta_r'(r_h)|}{2\sqrt{F(r_h)}}\,,
\ee
and in the extremal limit $r_h$ is a double root of $\Delta_r$. In the absence of Misner strings, with $w=w_+=w_-$, the horizon area is
\be
{\rm Area}=\Delta\phi\,\big|1-w\,\Omega_h\big|\,\frac{\sqrt{F(r_h)}}{a\,\Xi}\,\frac{u_+-u_-}{H(r_h,u_+)\,H(r_h,u_-)}\,.
\ee
The Maxwell equations can be expressed as $dG_i=0$, where the 2-forms $G_i$ are given in \cite{Ma:2026yij}. The electric and magnetic charges are then
\be
Q_{e\,i}=-\frac{1}{16\pi}\int G_i\,,\qquad Q_{m\,i}=\frac{1}{16\pi}\int dA_i\,,
\ee
integrated over the horizon, with $A_1=A_{(1),1}$, $A_2=A_{(1),2}$, $A_3={\mathcal A}^1_{(1)}$ and $A_4={\mathcal A}^2_{(1)}$. In the absence of Misner strings, they are the same for any 2-surface enclosing the black hole. The same is true of the angular momentum $J$, which is given by (\ref{angmom}) with $n=w\,\partial_t+\partial_\phi$ and the sum now over all four gauge fields, in the gauge for which each $n\cdot A_i$ again takes opposite values on the two axes.

These integrals can be evaluated in closed form. Since $n\cdot\omega_1$ and $n\cdot\omega_2$ vanish on the axes, only the terms linear in $u$ in the gauge potentials and their duals contribute to the charges. With
\bea
\hat p_i &=& p_i+aw\big[g^2\lambda_i-\hat\alpha^2\,\Xi\,(d_0\lambda_i-\Lambda_0\,p_i)\big]\,,\nn\\
\hat q_i &=& q_i-aw\big[g^2N_i-\hat\alpha^2\,\Xi\,(d_0N_i+\Lambda_0\,q_i)\big]\,,
\eea
the charges $(Q_{e\,i},Q_{m\,i})$ are $\frac{\mu\,\Delta\phi\,(u_+-u_-)}{8\pi a\sqrt\Xi}$ times $(\hat p_i,\hat q_i)$ for $i=1,3$ and $(\hat q_i,-\hat p_i)$ for $i=2,4$. The angular momentum is
\be
J=\left(\frac{\Delta\phi}{2\pi}\right)^2\frac{\big(g^2-\hat\alpha^2\,\Xi\,d_0\big)(u_+-u_-)^3}{16\,a\alpha\,\Xi\,\sqrt{\Delta_\theta(u_+)\Delta_\theta(u_-)}}\;\frac{S(u_3)L_u(u_4)-S(u_4)L_u(u_3)}{(u_3-u_4)\sqrt{S(u_3)S(u_4)}}\,,
\ee
where $u_3$ and $u_4$ are the other two roots of $\Delta_u$. For $\Delta\phi=2\pi$ and $\alpha,\ell\to0$, the angular velocity, surface gravity, horizon area, charges and angular momentum all reduce to those of \cite{Ma:2026yij}, with $J=\mu a{\mathcal N}/\Xi$. 

At $\alpha=\ell=0$, $\Delta_\theta=1-g^2(u^2+2uv)$, where the constant $v$ is given in (\ref{constants}). Thus, for $g\neq0$ and $v\neq0$, the two periods $\Delta\phi_\pm$ differ even without acceleration. Therefore, the rotating black holes of \cite{Ma:2026yij,Wang:2026xcr} have conical singularities unless $v=0$, which leaves at most seven independent charges. The additional parameters lift this restriction. Namely, for small $v$, there are neither conical singularities nor Misner strings if
\be
\alpha=\frac{ag^2v}{2\,\Xi M-a^2g^2d_1}+O(v^3)\,,\qquad \ell=2\mu a\,{\mathcal N}\alpha+O(v^3)\,.
\ee
Exact solutions of this type exist near each black hole with $v=0$ and distinct $\nu_A$, since the difference between the periods is linear in $\alpha$ at leading order. For several examples, we confirmed numerically that $W^2$, $\Delta_r$ and the norm of $n$ are positive outside the horizon up to the conformal boundary, so that there are no curvature singularities, acceleration horizons or closed timelike curves there. For example, for $\mu=1$, $a=\ft25$, $g=\ft45$, $\delta_i=(0.5,-0.1,-0.4,0.4)$ and $\gamma_i=(0.3,0.5,0.2,0.5)$, the two periods differ for $\alpha=\ell=0$, while for $\alpha=0.0060117$ and $\ell=0.0083635$ they are equal and Misner strings are absent. Moreover, the Jacobian of the horizon area, angular momentum and eight charges with respect to the ten parameters $(\mu,a,\delta_i,\gamma_i)$ is nonzero at the points tested, so that these quantities are all independent. As is the case for the accelerating AdS black holes of minimal gauged supergravity \cite{Cassani:2021dwa}, the conformal boundary of these eight-charge black holes is not conformally flat, since its Cotton tensor is nonzero at first order in $v$. Thus, the dual field theory lives on a deformed two-sphere, with position-dependent sources for the operators dual to the scalars. Although the eight charges are independent parameters of the solution, varying them also changes the boundary metric and the sources.

In the extremal limit, the near-horizon geometry is again AdS$_2$ fibred over the horizon. Supersymmetric black holes are extremal, since the Killing vector built from the Killing spinor is nowhere spacelike. We have found numerically that these include accelerating black holes with eight unequal charges and with both conical singularities and Misner strings absent. Namely, we imposed that $r_h$ is a double root of $\Delta_r$, $w_+=w_-$ and $\Delta\phi_+=\Delta\phi_-$, along with the condition for the gaugino equations \cite{Cacciatori:2008ek} to have a nontrivial solution. The gravitino equation is then also satisfied, and $W^2$ and $\Delta_r$ remain positive outside the horizon. Since their R-symmetry magnetic flux vanishes, these black holes have seven independent charges, as opposed to at most six without acceleration \cite{Hristov:2019mqp}.

\section{Discussion}

We have found accelerating, rotating dyonic black hole solutions in gauged STU supergravity, with pairwise-equal charges as well as with four electric and four magnetic charges. These solutions retain much of the structure of the Pleba\'nski--Demia\'nski family, in that the radial and angular functions are related by an inversion. On the other hand, the scalar charges give rise to a NUT-like sector that has no counterpart in this family. It includes accelerating black holes with NUT charge but no Kerr-like rotation which, unlike those with vanishing scalars \cite{Astorino:2023uim,Astorino:2024bfl}, cannot be mapped to the rotating solutions of section 2.1. 

Since the pairwise-equal charge case is relatively simple, we focused on this to study the various limits of the solution. In particular, the supersymmetric limit includes the black holes with spindle horizons that were conjectured in \cite{Ferrero:2021ovq}, along with generalizations of superstars. 

The eight-charge solution has two parameters in addition to those of the rotating black holes of \cite{Ma:2026yij,Wang:2026xcr}, associated with acceleration and NUT charge. These can be chosen such that there are neither conical singularities nor Misner strings, leading to black holes with eight independent charges that are regular on and outside the horizon, as opposed to at most seven without acceleration. Otherwise, the conical singularities can still be resolved by lifting to eleven dimensions, provided that the deficit angles and magnetic fluxes are suitably quantized. 

Given that acceleration is usually accompanied by a conical singularity, it is a rather interesting feature of these solutions that it can instead be used to remove one. Namely, the conical singularity due to acceleration cancels the one that arises from the combination of rotation, gauging and generic charges. This does not occur for pairwise-equal charges, for which there is no conical singularity to cancel in the absence of acceleration.

\section*{Acknowledgments}

We made extensive use of Claude (Anthropic), particularly in deriving the eight-charge solution in section 3, and checked the results independently with Mathematica.

\end{document}